# Quantifying The Divergence Between Operation-Based Complexity Metrics And Measured Energy Consumption In Edge Inference

[1]O.J. Akojede, [2]E.V. Kwuelum, [3]T.E. Hamzat
[1,2]Department of Biomedical Engineering, University of Lagos.
[3]Department of Mechanical Engineering, University of Lagos.
*daraakojede01@gmail.com*, *capitise90@gmail.com*, *hamtemilolu@gmail.com*

## Abstract

Floating Point Operations (FLOPs) and Multiply-Accumulate Operations (MACs) are often used as hardware-agnostic measures of neural network efficiency, but represent arithmetic workload instead of the energy implications of execution and data movement. In this paper, the reliability of these proxies is assessed on 43 frozen NNs deployed on a Raspberry Pi 4 and an ESP32-S3. Net board-input energy per inference was estimated using an external INA226 current monitor, repeated-inference windows, and adjacent-idle subtraction. INT8 inference was evaluated across both platforms, with FP32 inference additionally evaluated on the Raspberry Pi. 258 and 129 valid trials were produced on Raspberry Pi and ESP32-S3 respectively. For the primary CIFAR-10 and Speech Commands near-MAC pairs, depthwise models consumed 49.5% and 44.8% more energy on the Raspberry Pi and 82.4% and 88.9% more on the ESP32-S3, respectively, than their standard-convolution counterparts in INT8. For both platforms, measured latency was more strongly correlated with energy than all of the static predictors selected. These results demonstrate that MACs characterize broad energy scaling within a fixed deployment configuration but do not reliably capture energy differences between structurally distinct models across the tested platforms and runtimes.

## 1. Introduction

The deployment of Artificial Intelligence (AI) inference is also progressing from the cloud to edge computing, with the benefits of local processing decreasing reliance on off-site connections, as well as improving energy, latency, memory and privacy (Singh & Gill, 2023). Thus, a model can be deployed on certain target devices depending on its computation and energy consumption requirements, especially when deployed on resource-constrained devices.

Researchers and engineers often use static complexity metrics as proxies for deployment efficiency because they can be computed without measurements on the target hardware. Commonly reported metrics include FLOPs, MACs, and parameter counts, which are readily available and easy to compute before deployment and are independent of the target hardware configuration. Unfortunately, while operation counts may be measured as arithmetic workload, they do not always capture data movement or the hardware-dependent energy cost of computation.

Beyond computation, the energy consumed by neural networks is also influenced by activation lifetime, memory access, operator implementation, numerical precision, and runtime scheduling (Tu et al., 2023). Previous studies have also indicated that even if two models have the same number of FLOPs, their execution time on the same platform cannot be guaranteed to be the same due to the involvement of other factors such as memory access time (Ma et al., 2018), and that reductions in model size or operation count are not necessarily accompanied by a proportional decrease in energy consumption (Yang et al., 2017). Thus, the operation counts can be a measure of general workload scaling whilst concealing differences in energy consumption between different architectural models.

The limitations of operation counts as proxies for energy consumption have been demonstrated in previous studies. More generally, Henderson et al. (2020) found that computational reporting does not necessarily represent measured energy in ML systems. Wess et al. (2023) have found that latency is much more informative as an indicator of measured energy consumption compared to the operation count across several edge accelerators, and Speckhard et al. (2023) observed substantial variation in inference energy among neural-network architectures with similar FLOP counts on a mobile CPU, while reporting a substantially stronger association between measured inference latency and energy consumption. Lahmer et al. (2022) trained a layer and board model for NVIDIA edge boards and Guo et al. (2025) fused network structure and device encodings in a learned cross-device energy predictor. Operation count, however, may still be helpful within an insulated search space of a microcontroller (Banbury et al., 2021). Similarly, broader-edge benchmarks also reveal platform- and protocol-dependent behaviour (Bartoli et al., 2025b; Tschand et al., 2025; Baller et al., 2021). This study leverages the aforementioned evidence in evaluating the same set of model artefacts across different hardware classes to determine whether the predictive power of operation counts and their implied model rankings are stable, especially for models with different architectures and near-equal operation counts.

This paper makes three contributions. It first examines a controlled frozen 43-model corpus with different architecture configurations and prespecified standard-depthwise pairs having similar MAC counts. Second, it retains the common INT8 artifact corpus and input sequence while applying the same board measurement methods - external current monitoring, repeated-inference windows, and adjacent-idle subtraction - to the Raspberry Pi 4 and the ESP32-S3. Third, it distinguishes between platform-dependent model ranking and general workload scaling by comparing MACs with proxies generated from the graphs of the models and, more importantly, measured latency. The study is based on the following research questions:

1. How strongly do FLOPs and MACs correlate with measured inference energy across representative edge platforms?

2. Does this relationship differ between microcontroller-class and Linux-based edge systems?

3. Do graph-derived memory-aware metrics or measured latency explain energy consumption more effectively than operation counts alone?

4. Can structurally different models with closely matched operation counts reveal failures in operation-count-based energy estimates across hardware classes?

## 2. Materials and Methods

A controlled experiment was first conducted in which a predictor phase was separated from the measurement phase. Prior to exploring energy outcomes, data partitions, model corpus, task-quality criteria, deployment artifacts, static predictors, controlled comparisons, and exclusion rules were determined a priori. Those frozen artifacts were deployed in the measurement phase without retraining or graph modification and the latency and board-input energy were recorded under platform-specific controls for each of the valid trials in the study.

All INT8 artifacts were deployed across both hardware platforms, while FP32 artifacts were evaluated exclusively on the Raspberry Pi. The same full-integer INT8 TensorFlow Lite artifact, and deterministic order of inputs on the Raspberry Pi 4 and ESP32-S3 are used for the common cross-platform condition. A within-platform precision comparison was conducted using the Raspberry Pi FP32 and INT8 measurements. Each measured condition had three repeated measurement windows to provide a measure of technical variation to consolidate repeatability statements. The model corpus included application-like workloads as well as controlled probes with varying convolution type, channel width, spatial activation size, residual structure and concentration of parameters, and these variations were deliberately exaggerated to facilitate understanding of the relationships between a subset of these architectural conditions and the movement of data under the constraints of these conditions.

### *2.1 Model Corpus*

There were 4 reference-style workloads and 39 controlled architectural probes presented in the canonical sample of 43 trained neural networks, as illustrated by Figure 2.1.

Four different reference workloads were used:

a. ResNet-8 style CIFAR-10 image classifier (He et al., 2016; Saha et al., 2024),
b. Depthwise-separable convolutional network (DS-CNN) for keyword spotting (Bartoli et al., 2025a; Zhang et al., 2017),
c. Width-reduced MobileNet V2 visual wake word model (Datta et al., 2022; Sandler et al., 2018), and
d. A fully-connected ToyADMOS autoencoder for acoustic anomaly detection (Koizumi et al., 2019).

38 of the 39 probes formed eight replicated width families while the dense keyword-spotting bottleneck was a singleton control. These 9 groupings of probes and 4 reference models created 13 architecture-family clusters for the family-resampled analyses.

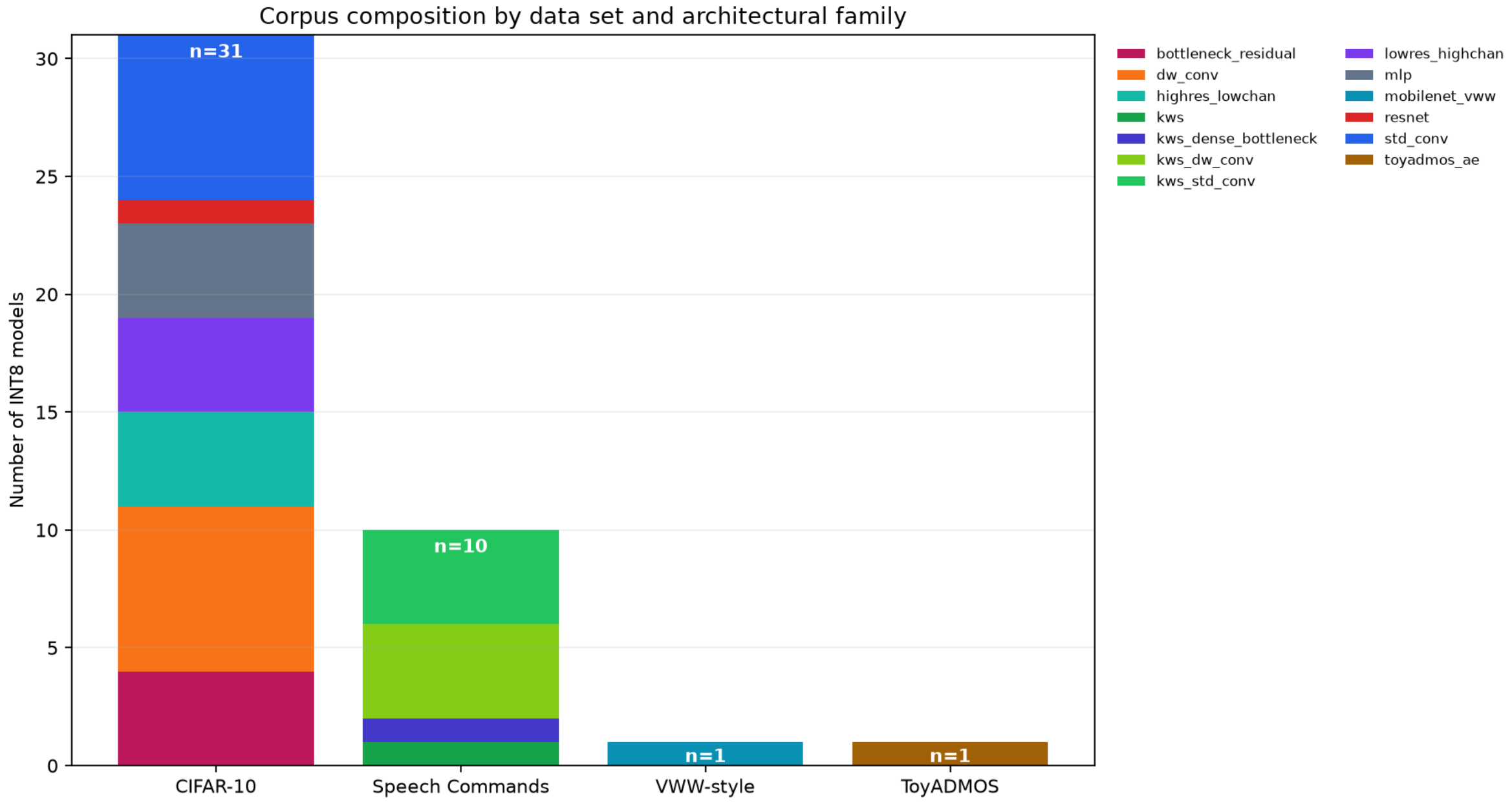

**Figure 2.1. Composition of the 43-model corpus.**

## ***2.2 Datasets, Training, and Deployment of Artifacts***

Four datasets were divided into fitting, validation, and held-out test sets using recorded seeds. Normalization statistics and post-training quantization representative samples were derived only from fitting data, test data was excluded from model selection, early stopping, normalization-statistic estimation, and quantization calibration.

### *2.2.1 CIFAR-10*

The official training set of 50, 000 images was split by seeded permutation into 45, 000 fitting and 5, 000 validation images. The images were standardized channel-wise using statistics from the fitting partition. Finally, the official test split (10,000 images) was kept to evaluate the results, and balanced accuracy was reported (Krizhevsky, 2009).

### *2.2.2 Speech Commands v0.02*

Speech Commands v0.02 was split into 36,923 fitting, 4,443 validation and 4,888 test examples from 12 classes using the published validation and testing lists; balanced accuracy was reported (Warden, 2018). Each one-second, 16 kHz recording was converted into a $49 \times 10$ MFCC feature matrix for the keyword-spotting models.

#### *2.2.3 Visual wake words*

A subset of COCO 2014 was balanced with positive labels for images where at least a non-crowd person area occupied 0.5% of the area of the image. The images were resized to 96 × 96 and normalised to [0, 1] range. Person-size and difficult-negative strata were retained in the 16,000-image fitting subset and 2,000 image disjointed validation and test subsets. Since this was not the official benchmark and only a subset, results are presented as VWW-style, not official MLPerf Tiny scores (Chowdhery et al., 2019; Lin et al., 2014).

#### *2.2.4 ToyADMOS*

The ToyCar training data and test data were converted to normalized 640-element spectral vectors. Normal recordings were partitioned into fitting and validation sets at the source-file level. The trained autoencoder was evaluated on a held-out test set containing both normal and anomalous recordings. Clip-level anomaly scores were derived from mean reconstruction errors, with performance evaluated using the area under the receiver operating characteristic curve (ROC AUC) and standardized partial AUC at a maximum false-positive rate of 0.1 (Koizumi et al., 2019).

Models were trained using TensorFlow/Keras and the Adam optimizer, with an initial learning rate of 0.001. The classification models used sparse categorical cross-entropy, while the ToyADMOS autoencoder used mean squared reconstruction error. A batch size of 128 was employed for the standard classification training procedure, with batch sizes of 64 and 512 used for the VWW-style MobileNetV2 and ToyADMOS autoencoder, respectively. Early stopping with a patience of 10 epochs was used to restore the best-performing weights, monitoring validation accuracy for classification models and validation loss for the autoencoder. A separate learning-rate reduction callback monitored validation loss, reducing the learning rate by a factor of 0.5 after four epochs without improvement, subject to a minimum learning rate of $10^{-6}$. Horizontal reflection and translation augmentation were employed for the CIFAR-10 models and small additive feature noise was employed on the keyword-spotting convolutional models. VWW-style condition had MobileNetV2, with a width multiplier of 0.35 and ImageNet initialization: the head of this network was trained, while the backbone was frozen before continuing fine tuning at a reduced learning rate, with the earlier and batch-normalization layers still frozen (Sandler et al., 2018). ToyADMOS autoencoder was trained with Adam and reconstruction loss using mse, and the best checkpoint was chosen based on the validation reconstruction loss. Model accuracy and task performance were assessed as a model-quality control measure..

All the selected model checkpoints were retargeted to FP32 TensorFlow Lite artifact and to a full-integer INT8 artifact with a maximum of 300 deterministic fitting examples used for calibration. To convert to INT8, only signed INT8 input-output tensors and integer TensorFlow Lite operators were used, which are the common representations in deployment, such as on the ESP32-S3 or LiteRT on the Raspberry Pi (David et al., 2021; Jacob et al., 2018). FP32 was kept on the Raspberry Pi as the runtime that was used, Linux LiteRT/XNNPACK, supports FP32 well. Operating FP32 on the ESP32-S3 would require a different slower execution path and significant increase in usage memory. Moreover, some models may be either inoperable or undeployable. The actual deployment format optimized for the ESP32-S3 is the full-integer INT8 TensorFlow Lite Micro models.

## ***2.3 Static Metrics and Controlled Comparison***

Static predictors were built prior to checking the hardware energy outcomes for all 43 models. The arithmetic predictor used was the deployed-graph MAC count, as shown in Table 2.1; the prespecified static byte-access proxy and its constituent quantities were alternatives for graph-structure.

**Table 2.1.** Static predictors.

| Static Quantity | Analytical Role | Definition | Unit | Interpretation |
| --- | --- | --- | --- | --- |
| Deployed-graph MAC count | Primary predictor | Sum of MACs across convolutional, depthwise, and fully connected operators. | MACs/inference | Arithmetic workload |
| Static byte-access proxy | Primary competing predictor | Input bytes + Output bytes + 2 × Intermediate activation bytes + Parameter bytes | Bytes/inference | Idealized data access demand |
| Activation output bytes | Secondary predictor | Sum of non-delegate operator-output tensor sizes in bytes | Bytes | Volume of intermediate activations |
| Parameter footprint | Secondary predictor | Unique weight and bias tensor bytes | Bytes | Stored model data required during inference |
| Peak live tensor estimate | Secondary predictor | Estimated maximum size of tensors simultaneously alive | Bytes | Approximate working memory pressure |
| TensorFlow Lite artifact size | Secondary predictor | Actual deployed .tflite file size | Bytes | Deployment storage footprint |
| Arithmetic intensity | Exploratory derived predictor | MACs/static byte-access proxy | MACs/byte | Graph-derived work per estimated byte |
| Operator composition | Exploratory structural predictor | Proportion of work assigned to convolution, depthwise convolution, fully connected, and other operators | Percentage/count | Describes the type (and not merely the amount) of computation |

The static byte-access proxy was calculated using Equation 2.1:

$$SB = B_i + B_o + 2AB_o + B_p$$

(2.1)

The static byte-access proxy is $SB$ and the input and output bytes are $B_i$ and $B_o$; $AB_o$ is the sum of the byte sizes of the output tensors of the deployed graph’s non-delegate operators; and $B_p$ is unique parameter bytes. The factor of two assumes that each intermediate output is a write and a subsequent read. It is designed as an idealized graph-derived proxy for the graph, and not a measure of traffic to cache, flash, PSRAM, or DRAM. Full results of the activation-multiplier sensitivity analysis are available in the public reproducibility repository, the information of activation adds value to the explanation, even if the size of the coefficient changes.

MACs were re-calculated based on the operator and shapes of the tensors deployed in TensorFlow Lite. One multiplication and one accumulation was considered one MAC. One MAC is conventionally represented as two arithmetic operations, such that FLOPS = 2 x MACs. For INT8 models, this quantity represents the equivalent operation-count convention rather than the number of FLOPs physically executed. Quantization changes operand precision but does not alter the graph MAC count in this corpus. Thus, the rankings and correlation coefficients for FLOPs and MACs are the same in this corpus, and the analysis is restricted to MACs as the sole independent evidence to not have to present a constant rescaling. There were 9 standard-depthwise couples who had fewer than 10% MAC count difference and they are given in Table 2.2. The accuracy of the model does not directly translate to the energy employed by the model while performing inference, but the difference in accuracy of both models (standard and depthwise) is also reported. Absolute differences in held-out balanced accuracy are reported in percentage points in Table 2.2.

There were a total of 35 standard/depthwise combinations with a MAC difference of < 50% (ranged from 0.203% to 49.817%). Since combinations of the same models occurred multiple times, these were not considered to be separate confirmatory tests. The percentage difference between paired MAC counts is given by Equation 2.2 where $M_d$ and $M_s$ are the depthwise and standard-convolution MAC counts, respectively..

$$\Delta_{MAC} = \frac{\left|M_d - M_s\right|}{(M_d + M_s)/2} \times 100\% \tag{2.2}$$

**Table 2.2**. Near-MAC standard/depthwise pairs.

| Standard Model | Depthwise Model | Standard MACs | Depthwise MACs | MAC Difference | Standard Static Bytes | Depthwise Static Bytes | Static Byte Increase (%) | Activation Byte Increase (%) | Quality Difference |
| --- | --- | --- | --- | --- | --- | --- | --- | --- | --- |
| std_conv_32 | dw_conv_64 | 7,963,264 | 8,049,280 | 1.074% | 193,850 | 539,610 | 178.4% | 288.9% | 1.13 pp |
| std_conv_36 | dw_conv_72 | 9,954,000 | 9,829,584 | 1.258% | 225,462 | 608,394 | 169.8% | 288.9% | 0.72 pp |
| std_conv_40 | dw_conv_80 | 12,165,920 | 11,781,920 | 3.207% | 258,802 | 677,562 | 161.8% | 288.9% | 1.52 pp |

| Standard Model | Depthwise Model | Standard MACs | Depthwise MACs | MAC Difference | Standard Static Bytes | Depthwise Static Bytes | Static Byte Increase (%) | Activation Byte Increase (%) | Quality Difference |
| --- | --- | --- | --- | --- | --- | --- | --- | --- | --- |
| std_conv_28 | dw_conv_56 | 6,193,712 | 6,441,008 | 3.915% | 163,966 | 471,210 | 187.4% | 288.9% | 4.40 pp |
| std_conv_24 | dw_conv_48 | 4,645,344 | 5,004,768 | 7.449% | 135,810 | 403,194 | 196.9% | 288.8% | 4.43 pp |
| kws_std_conv_32 | kws_dw_conv_64 | 3,238,464 | 3,245,056 | 0.203% | 119,030 | 262,102 | 120.2% | 297.5% | 1.17 pp |
| kws_std_conv_28 | kws_dw_conv_56 | 2,494,968 | 2,555,392 | 2.393% | 98,178 | 228,070 | 132.3% | 297.4% | 1.07 pp |
| kws_std_conv_24 | kws_dw_conv_48 | 1,848,240 | 1,946,880 | 5.198% | 79,054 | 194,422 | 145.9% | 297.4% | 0.82 pp |
| kws_std_conv_20 | kws_dw_conv_40 | 1,298,280 | 1,419,520 | 8.922% | 61,658 | 161,158 | 161.4% | 297.3% | 2.37 pp |

## *2.4 Hardware Platforms and Pre-Inference Preparation*

The Raspberry Pi 4 was configured with LiteRT 2.1.6+XNNPACK, one inference thread, CPU core 3 used for all inferences and CPU core 2 for the logger, an inference performance setting of 1.8 GHz and an independent fan placed stationary alongside the board to maintain board temperature reasonably constant. The ESP32-S3 was configured with TensorFlow Lite Micro 1.4.0 and ESP-NN version 1.4.1, pinned in the component manifest. The processor operated at 240 MHz with optimized kernels enabled, model artifacts mapped from flash memory, and input banks and the tensor arena stored in PSRAM (Espressif Systems, 2026a, 2026b). Because the differences in the internal execution environments were part of the research question, these platforms did not have to be forced to use the same execution environments. The same INA226 module was used for both boards, with an INA226 nominal shunt resistance value of 0.002-ohm and a 9 ms update interval (Linux Kernel Developers, 2022; Texas Instruments, 2024).

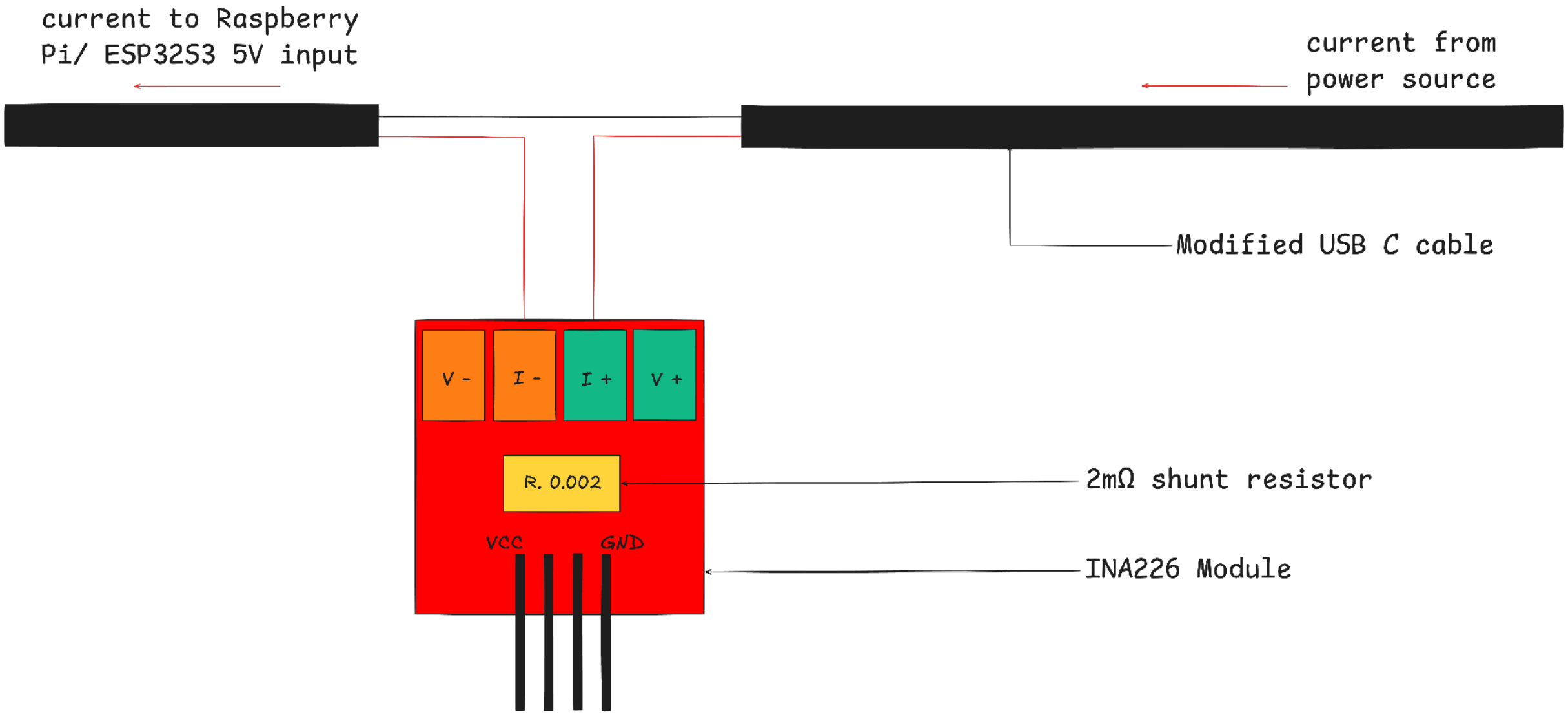

**Figure 2.2.** Board-input measurement path.

The electrical zero (EZ) characterization with Arduino Nano resulted in an apparent current of -0.070 mA with 4 repetitions. This value was not subtracted from the power readings since it is very small compared to the load signal measured and mostly cancels out during the active-minus-idle subtraction procedure. The test setup is shown in Figure 2.3a and Figure 2.3b shows serial monitor logs from the test.

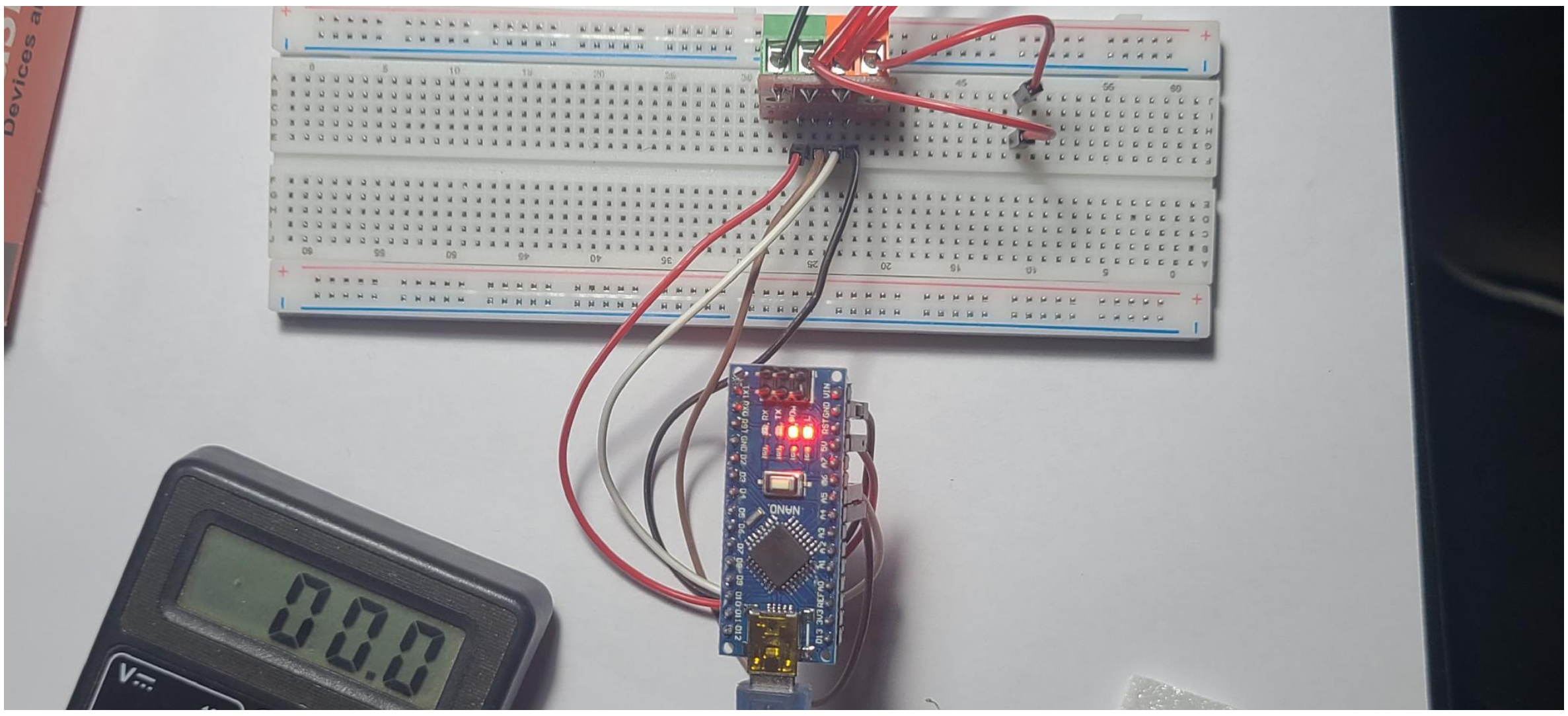

**Figure 2.3a.** INA226 electrical-zero test setup.

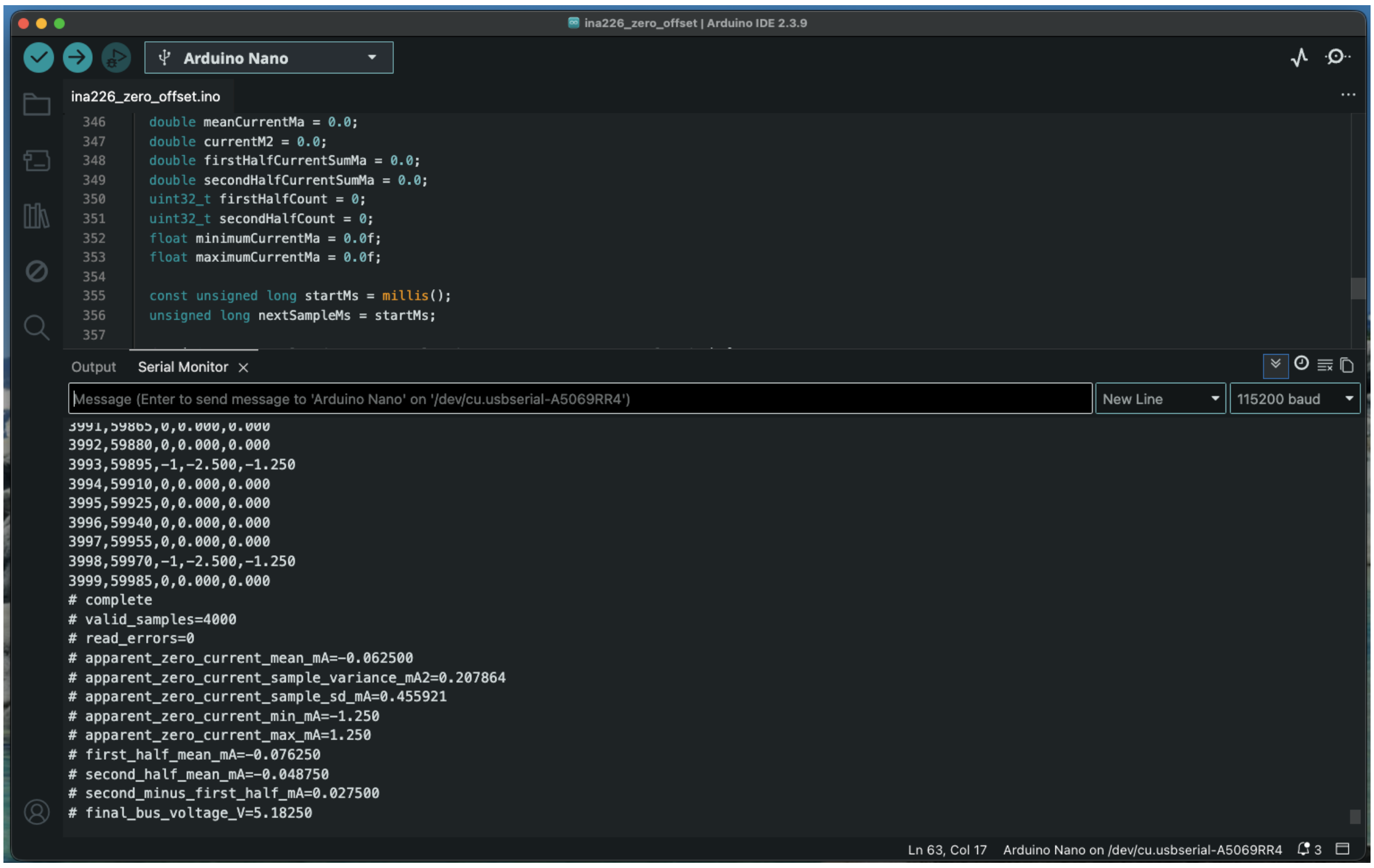

**Figure 2.3b.** INA226 electrical-zero test output.

The four Frozen Input Banks (one for each data set) set the measurement stimuli across the different models and platforms. Ordering and examples were the same for FP32 and INT8 conditions. 100% of Raspberry Pi artifacts (86 artifacts) and 100% of the ESP32-S3 INT8 artifacts (43 artifacts) passed deployment smoke testing prior to formal measurement. The loading, allocation, input-bank loading and warm-up of the model was performed offline on a Raspberry Pi.

On ESP32-S3, an active window also included input copying, call to the model, and retrieval of the output, and the per-invocation latency measured here only included the time taken for the TensorFlow Lite Micro Invoke call. Repeated inference started with the ESP32-S3 driving GPIO4 to high, which generated a rising edge on Raspberry Pi GPIO17 and driving it back down to low at the end of repeated inference, which generated a falling edge. The timestamp for these two edges has been obtained from the Raspberry Pi using the monotonic clock used for the INA226 power samples. This clearly specified what power reading was in the active inference window. The hardware signal was required as ESP32 timestamps and serial messages via the USB are not synchronized on the same clock and thus in the course of transmitting serial messages, delays may occur, which are avoided by using GPIO edges.

Technically, the ESP32 could communicate with the INA226, but the experiment would be compromised to run the inference and measure itself using the same board, as is highlighted in the steps below.

a. Reading the INA226, formatting records, and transmitting or storing them would consume ESP32 processor time and electrical energy. The measurement would then include the logger’s overhead.
b. A TensorFlow Lite Micro invocation occupies the processor for part of the trial. INA226 polling could be delayed or stopped while inference runs, causing precisely the most important power samples to be missed.
c. Running the logger on the ESP32’s second core would still increase board power and could affect memory contention, scheduling, and inference latency.
d. The ESP32 has much less memory and storage for retaining complete timestamped power logs.

### *2.5 Trial Ordering and Record Structure*

All model-precision conditions were evaluated within each technical repetition using randomized trial schedules to reduce systematic confounding by execution order, temperature and temporal drift. The Raspberry Pi schedule consisted of 86 model–precision conditions per repetition while the ESP32-S3 schedule had 43 INT8 conditions. The condition identity, the order in which conditions were executed, latency, the number of inferences, the outputs of the power-integrations, the voltage, the temperature, the timing gaps, the idle drift, the validity and the evidence paths are recorded in the trial registers.

### *2.6 Formal Measurement Procedure and Statistical Analysis*

For each formal trial, 25 warm up invocations were used, followed by a 5-second settling window and 10-second pre-idle, active, and post-idle windows. In the active window, the model was called many times in the specified target duration while the latency time of each successful Invoke call was measured separately. These values were then used to determine the net energy per inference with Equation 2.3.

$$N_e = (E_a - P_m D_a) \div C_i \tag{2.3}$$

$N_e$ is the net board-input energy per successful inference, $E_a$ is the total energy measured during the active window by trapezoidal integration of the timestamped INA226 power measurements, $P_m$ is the mean of the adjacent pre-idle and post-idle average powers, $D_a$ is the active-window duration, and $C_i$ is the number of successful model invocations. So $P_m D_a$ estimates the baseline board energy that would have been consumed over an equivalent duration in the absence of repeated inference ( $P_m \times D_a$ = energy = power × duration).

The Raspberry Pi's CPU frequency, affinity, temperature, bus voltage, timing gaps, idle drift and throttling state were verified for adherence to rules that were predeclared. A separate serial controller was used to send the frozen trial commands and the ESP32-S3 power and GPIO phase events were captured by the Raspberry Pi. A very light constant load, active only, was added by the GPIO marker of the ESP32-S3 in the measured area of the ESP32.

Three technical repetitions were performed in each condition and condition averages were used at the corpus level. Linear association was measured using Pearson correlation on the stated raw scale or on the log10 scale and rank association was measured using Spearman correlation. Using seed 20260827, 10,000 bootstrap resamples of 13 architecture families were calculated, without separating width variants from other, statistically equivalent, architecture types. Trial repetitions were used to quantify measurement variability and were not treated as independent model-level observations in the corpus-wide analyses.

## 3. Results

### *3.1 Trial Completion and Quality of Measurements*

All Raspberry Pi and ESP32-S3 trial acceptors contained full power and latency evidence. Repeatability was compared between the two platforms, as shown in Figure 3.1. The median, and maximum, ESP32-S3 repeat-level energy coefficient of variation were 0.313% and 1.728% respectively. The minimum bus voltage was 5.196 V, maximum device temperature was 36.2 °C, maximum absolute idle drift was 1.111%, and the largest power-poll gap was 28.488 ms which is lower than 50 ms. A secondary voltage-times-current integration reproduced the ESP32-S3 condition ordering (Pearson $r = 0.998$ with the primary power register, raw).

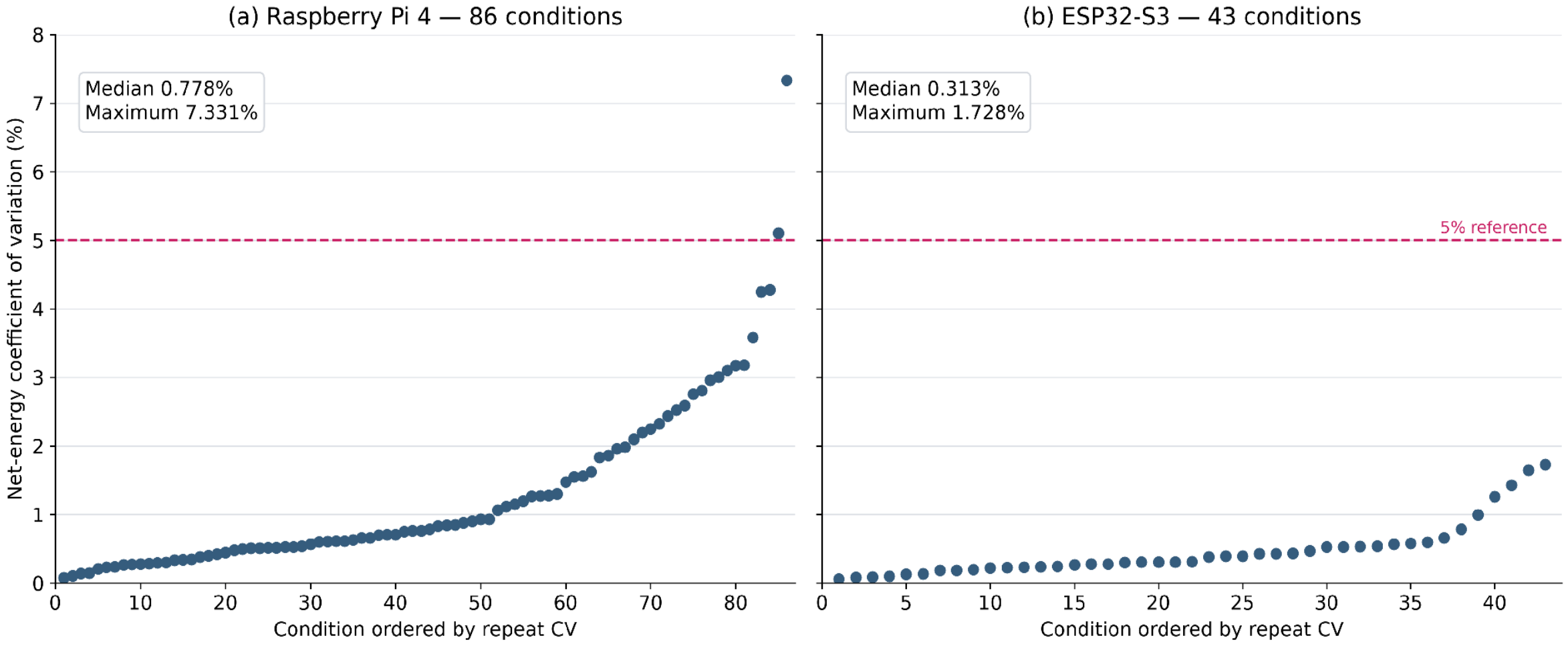

**Figure 3.1.** Net-energy repeatability on both platforms.

### *3.2 Corpus-wide Predictor Relationships*

Across both precision conditions, Raspberry Pi net energy ranged from 31.62 to 4,795.94 μJ per inference, while ESP32-S3 INT8 net energy ranged from 796.30 to 35,572.68 μJ per inference. Despite this, MAC count continued to show high correlation with energy: 0.895 for Raspberry Pi FP32, 0.973 for Raspberry Pi INT8 and 0.877 for ESP32-S3 INT8. The reported full-corpus correlations were calculated using all 43 models. Sensitivity analyses yielded log-scale MAC-energy correlations ranging from 0.967 to 0.981 for Raspberry Pi INT8 and from 0.849 to 0.895 for ESP32-S3 INT8 with the removal of an entire architecture family. Measured latency was the strongest correlate of energy on both platforms (log-scale $r = 0.995$ for Raspberry Pi INT8 and 0.995 for ESP32-S3), whereas ESP32-S3 log-scale correlations were 0.602 for the static byte-access proxy, 0.718 for activation-output bytes, 0.071 for artifact size, and 0.028 for parameter bytes (Figures 3.2 and 3.3).

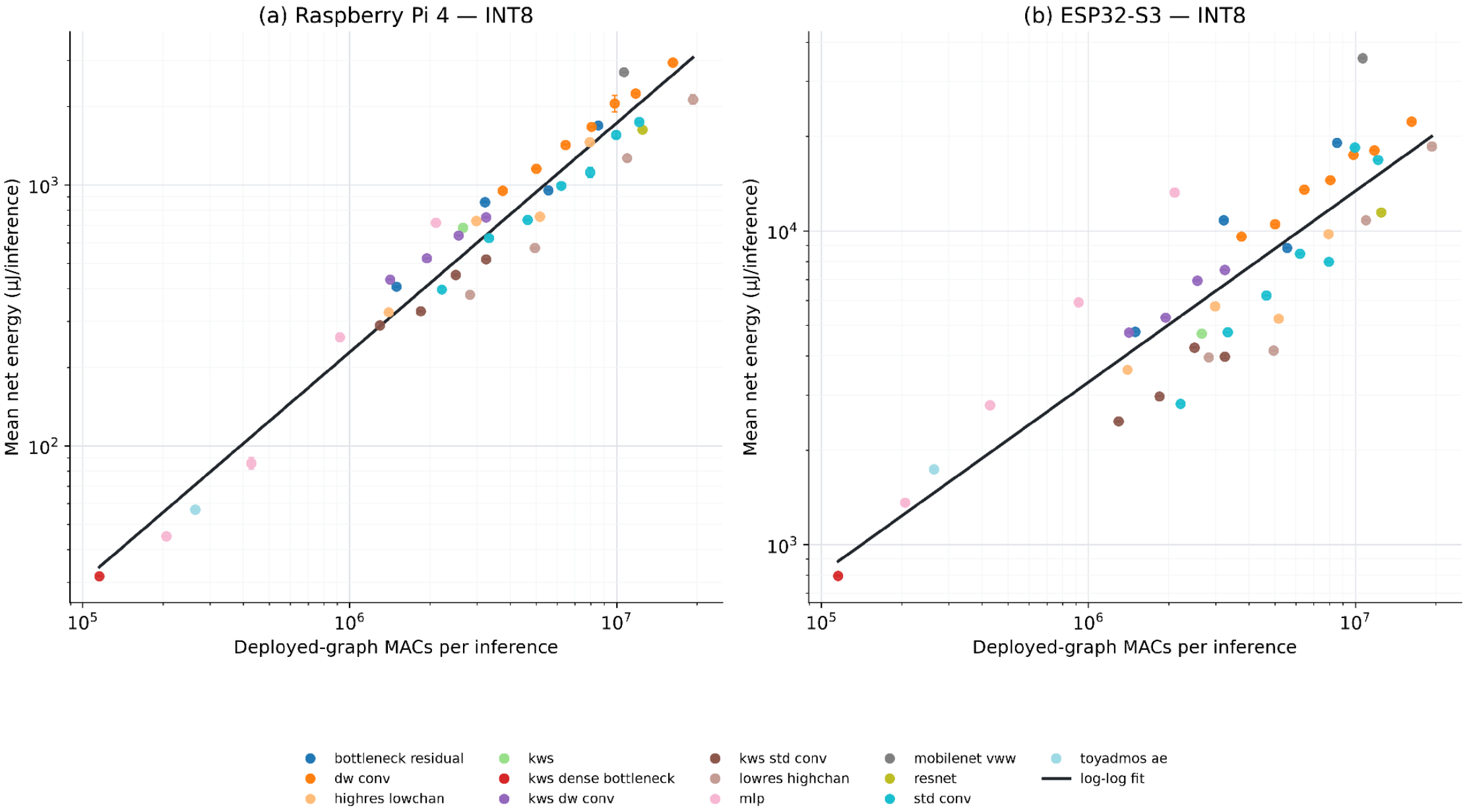

**Figure 3.2.** INT8 net energy versus MAC count.

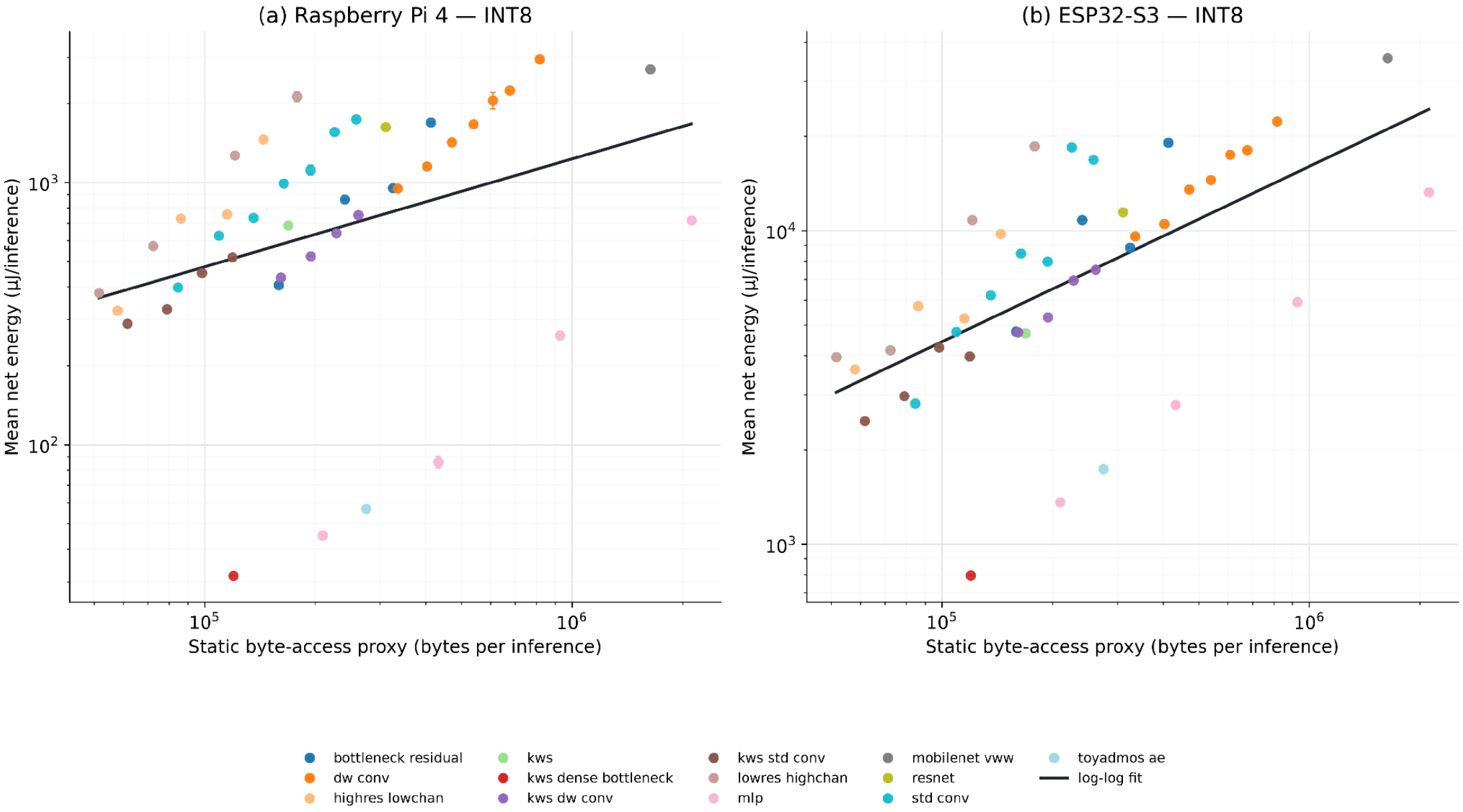

**Figure 3.3.** INT8 net energy versus static byte-access proxy.

### *3.3 Task-Adjusted and Residual Analyses*

Table 3.1 presents ordinary least-squares regressions comparing MAC count combined with parameter bytes against MAC count combined with the static byte-access proxy, with adjustment for categorical workload effects. On Raspberry Pi, the use of static byte-access proxy resulted in a higher total R-squared (from 0.947 to 0.989 for FP32, and from 0.889 to 0.911 for INT8), and lower RMSE. For the ESP32-S3, the same replacement resulted in an R-squared value of 0.896 and an RMSE of 2,232.1 microjoules, compared to 0.849 and 2,694.5 microjoules, respectively, for the original sensor (MAC-plus-parameter-bytes specification). When the static byte proxy was added to the prespecified unadjusted log analysis, the explained variation of energy increased from 76.9% to 94.4% for the ESP32-S3 while the same analysis for the Raspberry Pi increased from 94.8% to 96.4%. The aim of these assessments is to prevent differences in data sets or tasks from being interpreted as MAC count or memory demand differences. It poses questions about the validity of MACs and other predictors as measured by the differences in energy.

**Table 3.1.** Task-adjusted energy regressions.

| Condition | Predictor set | MAC coefficient | Second coefficient | R-squared | RMSE (microjoules) |
| --- | --- | --- | --- | --- | --- |
| Raspberry Pi FP32 | MACs + parameter bytes | 1,128.9 | 353.5 | 0.947 | 277.5 |
| Raspberry Pi FP32 | MACs + static bytes | 1,017.7 | 498.1 | 0.989 | 124.5 |
| Raspberry Pi INT8 | MACs + parameter bytes | 626.7 | 11.3 | 0.889 | 237.2 |
| Raspberry Pi INT8 | MACs + static bytes | 622.3 | 127.4 | 0.911 | 212.2 |
| ESP32-S3 INT8 | MACs + parameter bytes | 4,895.6 | 1,164.1 | 0.849 | 2,694.5 |
| ESP32-S3 INT8 | MACs + static bytes | 4,547.0 | 2,234.3 | 0.896 | 2,232.1 |

Continuous predictors were standardized before fitting. Coefficients represent changes in net inference energy (µJ) associated with a one-standard-deviation increase in the corresponding predictor. Raspberry Pi regressions adjusted for six task-role categories, whereas ESP32-S3 regressions adjusted for four consolidated task domains. Reported $R^2$ and RMSE values characterize in-sample model fit.

### *3.4 Near-MAC Comparisons*

In Figure 3.4, two pairs of models are shown that have nearly equal numbers of MACs. For the CIFAR-10 pair, the depthwise model consumed 49.5% more energy on the Raspberry Pi and 82.4% more energy on the ESP32-S3 than its standard-convolution counterpart.. Thus, in the Speech Commands pair, the difference between MAC is only 0.203%, while the energy difference between the two models on the Raspberry Pi and ESP32-S3 is 44.8% and 88.9% respectively. The same was observed in Raspberry Pi FP32 measurements. Across the two primary INT8 comparisons on both platforms, the members of the pairs with longer invocation latency also exhibited greater net inference energy, while their incremental active-power differences remained within approximately 5%.

There were nine standard/depthwise comparisons in the broader set with differences in MAC less than 10%. The depthwise model required greater energy consumption in all nine comparisons with the Raspberry Pi models and eight out of nine comparisons with ESP32-S3 models. These comparisons help to substantiate the conclusions that similar counts of MACs can hide significant energy differences. Since the paired models vary in both the type of convolution and the width of the channels, it is not possible to show from the results that these differences are due to the convolution type alone.

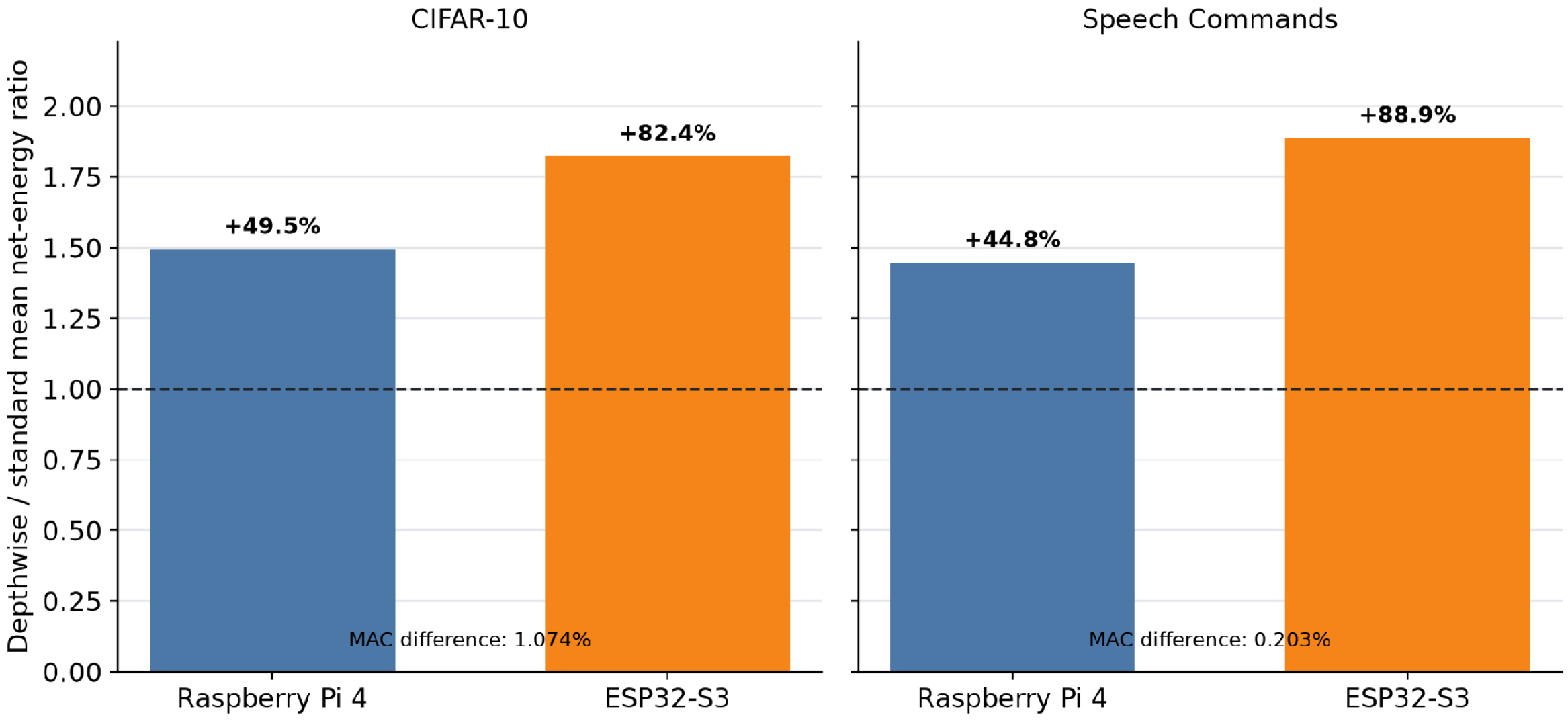

**Figure 3.4.** Near-MAC energy differences across platforms.

### *3.5 Latency, Cross-Platform Ranking, and Precision*

Measured invocation latency was the strongest energy correlate on both platforms (log-scale Pearson $r = 0.995$ for Raspberry Pi INT8 and 0.995 for ESP32-S3), as shown in Figure 3.5. Across the 43 common INT8 models, platform energy rankings remained related but not interchangeable (Figure 3.6a). On the Raspberry Pi, INT8 reduced net energy relative to FP32 for all 43 models (median reduction 32.8%; range 7.1%–85.0%), as shown in Figure 3.6b. FP32 was not an ESP32-S3 measurement condition.

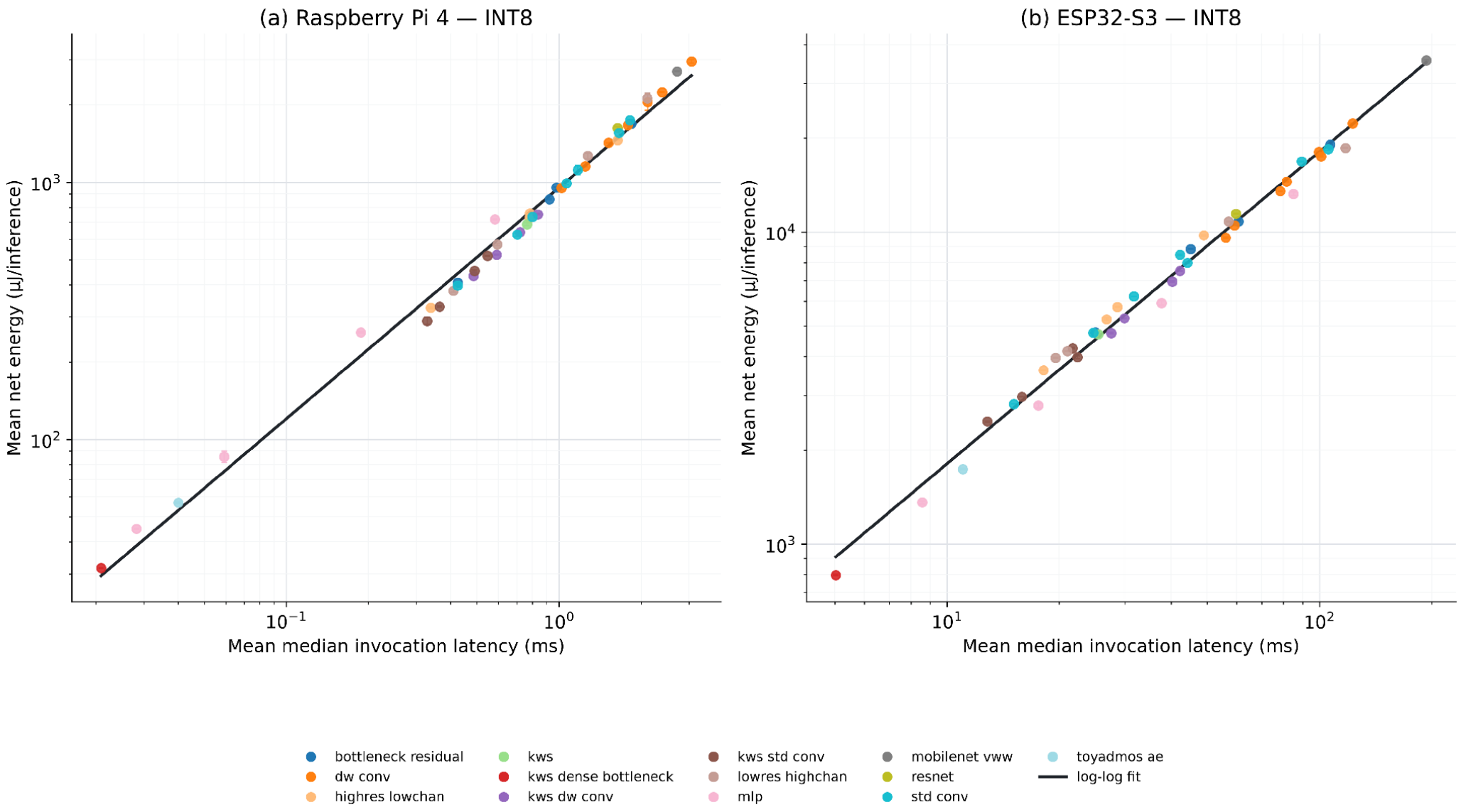

**Figure 3.5.** INT8 net energy versus invocation latency.

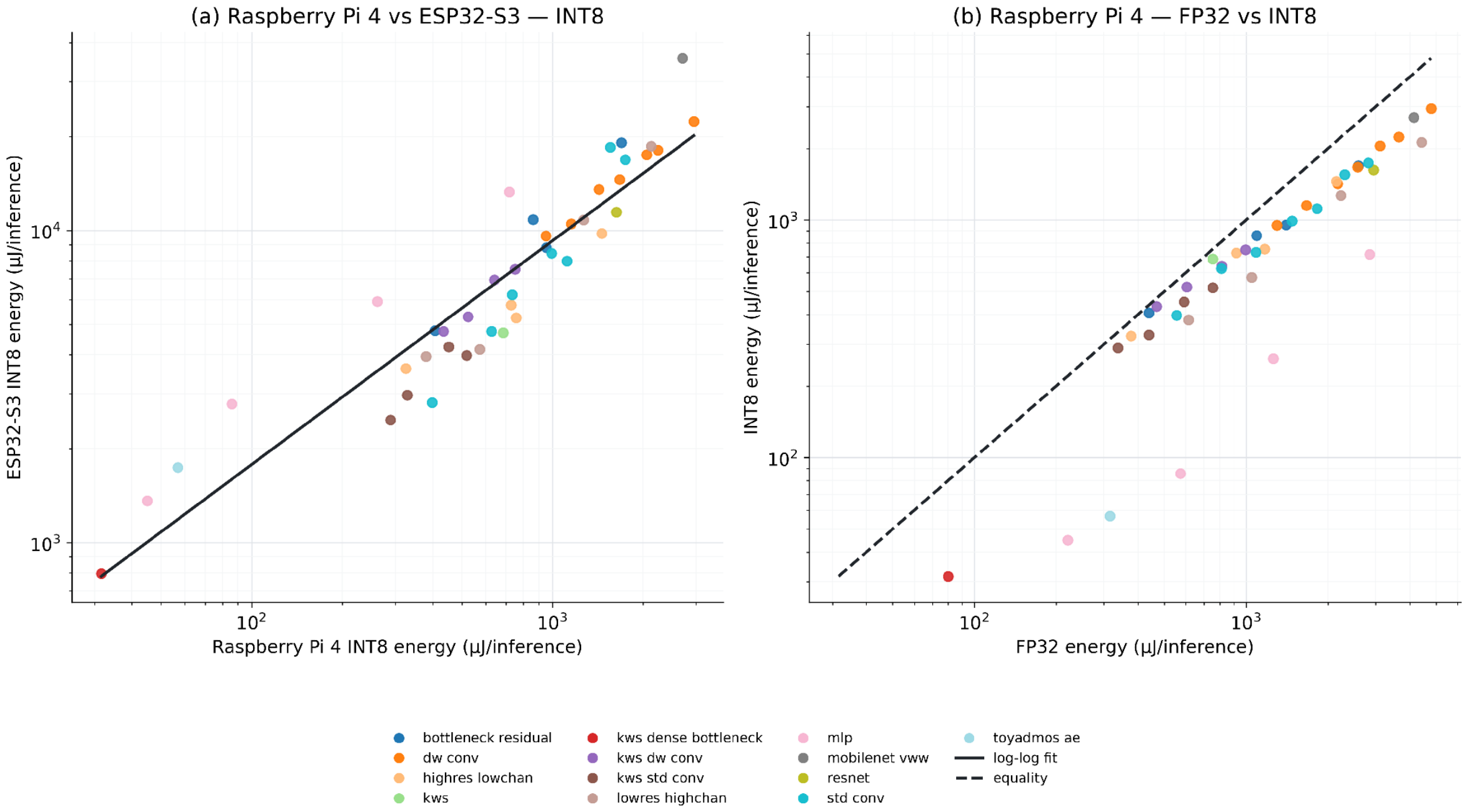

**Figure 3.6.** Cross-platform and Raspberry Pi precision comparisons.

## 4. Discussion

At the end of the experiment, the problem of broad prediction and local model selection would be successfully separated. The energy rankings using the common int8 were strongly correlated and the energy gaps for the primary near-MAC were larger on the ESP32-S3. However, MACs are not reliable hardware independent selectors in situations where the structurally distinct models have similar arithmetic workloads (Figures 3.2 and 3.4) and are useful for wide range scaling of workloads within a fixed deployment environment.

However, the performance of the static byte-access proxy was worse than MAC count on both platforms. It did, however, bring some log-scale explanatory value when included alongside MAC count in the regression analysis, particularly on ESP32-S3. That is a limitation on the findings, though, because the proxy is a graph-based count and the experiment didn't capture any physical flash, PSRAM, cache, DRAM or bus traffic. The same general result emerged from an analysis using the proxy activation multipliers ranging from one to four: the static-byte proxy conveys information in addition to MAC count. But its contribution was different depending on the extent to which activation movement was weighted.

The best energy correlate on both platforms was measured invocation latency (Figure 3.5). For the primary near-MAC pairs, the direction of the measured energy differences agreed with the direction of invocation-latency differences, while incremental active power varied comparatively little. That makes the duration of the execution the first order arithmetic answer to the energy gap measured. It does not reveal the underlying (latency) cause for the runtime difference, and latency is still a deployment time, platform specific value not an easily replaceable design-time value for MAC count.

For the 43 common INT8 conditions, the median board power for ACTIVE on the ESP32-S3 was 0.429 W and on the Raspberry Pi was 3.423 W, and the median power over the matched idle conditions was 0.181 W and 0.913 W, respectively. But the median invocation latency was 40.240ms for ESP32-S3 and 0.782ms for Raspberry Pi. For this corpus and these runtimes, interaction time was more important than the microcontroller's power savings. This workload specific result illustrates why device power class is not enough for energy per inference prediction.

In a now archived ESP32 campaign running with ESP-NN v1.3.1, the depthwise energy was 19.9% and 2.3% higher than standard energy. With the same model artifacts and input banks, depthwise energy, however, was 82.4% and 88.9% higher under ESP-NN 1.4.1. A potentially relevant implementation change in ESP-NN was the correction and reactivation of the optimized $3 \times 3$ standard-convolution path (Espressif Systems, 2026c; commit 0c428a3). Since the model graphs and MAC counts did not change, this comparison also directly demonstrates that MACs do not encode runtime-kernel selection. The release of September 4 contains other changes, so the comparison establishes runtime dependence but does not isolate the commit as the sole cause for this extreme disparity in runtime behaviour.

The Raspberry Pi precision comparison yields a standalone result: INT8 resulted in a net energy decrease for all 43 models despite a constant number of graph MACs. This emphasizes the importance of considering precision, time, and hardware characteristics as deployment factors, and not simply energy from arithmetic count alone.

When combined with precision findings, the cross-platform findings and precision within a single platform (i.e., the Raspberry Pi FP32/INT8 pairs) explain various aspects of the study. A single hardware-independent energy-per-MAC coefficient was insufficient to characterize the observed differences across the evaluated hardware, runtime and precision conditions.

## 5. Limitations

Hardware evidence was obtained from one physical Raspberry Pi 4 and one physical ESP32-S3. Three randomized repetitions quantify technical repeatability within those units but not board-to-board or manufacturing variation. Family-clustered bootstrap intervals address dependence among related model widths; they do not create hardware-unit replication.

The INA226 calculations use the module's nominal 0.002-ohm shunt value and were not traceably multipoint calibrated. The recorded electrical-zero result, adjacent-idle subtraction, repeatability, and agreement between the INA226 power register and voltage-times-current sensitivity channel strengthen within-experiment comparisons but the readings do not claim traceable absolute energy accuracy. The monitor produced about 111 physical result updates per second; faster software polling reduced the chance of missing an update but did not increase physical measurement bandwidth of the monitor.

The static byte-access proxy does not measure cache misses, memory-stall cycles, tensor placement, flash traffic, PSRAM traffic, or physical data transfers. No Raspberry Pi performance-monitoring-unit counters or ESP32-S3 bus-traffic counters were retained, so lower-level mechanisms such as cache behavior, optimized-kernel choice, tensor reuse, and operator fusion cannot be isolated. Results apply to the fixed one-thread LiteRT/XNNPACK Raspberry Pi configuration and the fixed TensorFlow Lite Micro 1.4.0/ESP-NN 1.4.1 ESP32-S3 configuration. The archived ESP-NN 1.3.1 campaign demonstrates runtime-version sensitivity but does not isolate one physical mechanism.

The role-based corpus deliberately contains more CIFAR-10 probes than models from the other tasks. Family-balanced, leave-one-family-out, clustered-bootstrap, and task-adjusted analyses reduce but do not eliminate this composition effect. VWW-style and ToyADMOS conditions broaden the operator and input coverage but lack within-task architectural replication. The prespecified standard/depthwise pairs also change channel width as well as convolution type, so their energy gaps cannot be attributed causally to convolution type alone.

Only INT8 was common to both platforms; FP32 conclusions are limited to the Raspberry Pi. The ESP32-S3 conformance sweep produced one changed predicted class among 5,040 classification comparisons, so exact desktop to ESP32 numerical equivalence is not claimed, although the frozen ESP32 artifact and input bank were the objects actually measured. GPIO4 was held high only during ESP32-S3 inference to mark the active phase and contributed a small consistent active-only electrical load that was not independently metered. The study evaluates one runtime and control configuration per platform and should not be generalized to every Raspberry Pi, ESP32-S3, runtime, thread count, or frequency policy.

## 6. Future Work

Future work will use the completed measurements to develop a cross-hardware regression model for estimating net board-input energy when a model has not yet been physically measured on the target device. Candidate inputs will include compiled-graph MAC count, parameter and activation bytes, the static byte-access proxy, and recorded platform characteristics. A calibration-assisted variant will first run a small fixed kernel suite on a new device and use its timing and power signature as additional predictors.

Development will begin with transparent baselines: MAC-only regression, MACs combined with memory-related graph features, the existing static byte-access proxy, and device-specific operator or fused-kernel regression. Tree-based or hierarchical models will be considered only if they improve held-out performance. Evaluation will withhold complete architecture families and physical devices and will report energy-prediction error, model-ranking accuracy, prediction-interval coverage, and the error incurred when the predictor selects a supposedly efficient model. Measurements from additional physical units and hardware classes will be required before presenting the resulting equation as generally transferable.

## 7. Conclusion

Across 43 common INT8 models, MAC count described broad energy scaling on both platforms but with materially different strength: log-scale Pearson r was 0.973 on the Raspberry Pi 4 and 0.877 on the ESP32-S3. Across-platform energy measurements were strongly associated on the log scale (Pearson $r = 0.931$), with strong but non-identical model rankings (Spearman $\rho = 0.941$).

The ordering followed latency rather than a large change in incremental power, and the size of the gap changed materially across platforms and ESP-NN versions. The static byte-access proxy added complementary log-scale information after MAC count, particularly on the ESP32-S3, but did not measure the physical mechanism.

Operation counts are therefore useful arithmetic descriptors and broad within-platform predictors, but they are insufficient as hardware-independent energy selectors for structurally different models. Platform-aware measurement or predictors that capture realized execution are required when deployment decisions depend on fine-grained model ranking.

## Data and Analysis Artifacts

The reproducibility materials include the 258-trial Raspberry Pi register, the 129 accepted ESP-NN 1.4.1 ESP32-S3 trial summaries, frozen schedules, model and input manifests, analysis code, validation reports, tables and figures. Complete raw power, GPIO, serial and latency records for the Raspberry Pi trials and final ESP-NN 1.4.1 campaign are publicly available as release assets. The superseded ESP-NN 1.3.1 campaign is also available as historical evidence. SHA-256 manifests identify source evidence and generated outputs. Family-clustered analyses use seed 20260827 and 10,000 resamples. The repository, evidence archives and download links are available at: https://github.com/dvrvsimi/mac-on-edge-study.

**Ethical statement.** This study involved computational analysis of existing publicly available datasets and hardware-based inference measurements. No human participants were recruited, and no new human-subject data were collected.

**Funding.** Hardware components and conference admission tickets were funded by the authors.

**Conflicts of interest.** The authors have no conflict of interest to declare.

**Use of generative AI.** OpenAI Codex was used in the editing and enhancement of the grammar, clarity, and presentation of the statistical analysis of this paper. However, the ideas, arguments, conceptual framework, interpretations and final content are entirely those of the authors, who retain full responsibility for the accuracy, integrity and final version of the paper.

# Appendix A. Frozen 43-Model Corpus

Table A.1 lists the deployed INT8 graph characteristics and held-out task score for every frozen model. Balanced accuracy is reported for classification models and area under the receiver-operating-characteristic curve (AUC) for ToyADMOS. Static bytes use Equation 2.1.

**Table A.1. Frozen model corpus and task scores.**

| Model | Task / family | MACs | Static bytes | Held-out task score |
| --- | --- | --- | --- | --- |
| bottleneck_residual_12 | cifar10 / bottleneck_residual | 3,207,648 | 241,038 | Bal. acc. 65.61% |
| bottleneck_residual_16 | cifar10 / bottleneck_residual | 5,554,816 | 325,514 | Bal. acc. 70.11% |
| bottleneck_residual_20 | cifar10 / bottleneck_residual | 8,540,960 | 412,582 | Bal. acc. 69.86% |
| bottleneck_residual_8 | cifar10 / bottleneck_residual | 1,499,456 | 159,154 | Bal. acc. 60.91% |
| dw_conv_40 | cifar10 / dw_conv | 3,740,560 | 335,562 | Bal. acc. 69.87% |
| dw_conv_48 | cifar10 / dw_conv | 5,004,768 | 403,194 | Bal. acc. 70.95% |
| dw_conv_56 | cifar10 / dw_conv | 6,441,008 | 471,210 | Bal. acc. 72.70% |
| dw_conv_64 | cifar10 / dw_conv | 8,049,280 | 539,610 | Bal. acc. 77.23% |
| dw_conv_72 | cifar10 / dw_conv | 9,829,584 | 608,394 | Bal. acc. 79.05% |
| dw_conv_80 | cifar10 / dw_conv | 11,781,920 | 677,562 | Bal. acc. 78.26% |
| dw_conv_96 | cifar10 / dw_conv | 16,202,688 | 817,050 | Bal. acc. 80.71% |
| highres_lowchan_12 | cifar10 / highres_lowchan | 2,986,104 | 86,238 | Bal. acc. 54.48% |
| highres_lowchan_16 | cifar10 / highres_lowchan | 5,161,120 | 115,082 | Bal. acc. 59.44% |
| highres_lowchan_20 | cifar10 / highres_lowchan | 7,925,960 | 144,502 | Bal. acc. 63.58% |
| highres_lowchan_8 | cifar10 / highres_lowchan | 1,400,912 | 57,970 | Bal. acc. 50.20% |
| lowres_highchan_24 | cifar10 / lowres_highchan | 2,820,336 | 51,618 | Bal. acc. 67.11% |
| lowres_highchan_32 | cifar10 / lowres_highchan | 4,940,096 | 72,378 | Bal. acc. 68.95% |
| lowres_highchan_48 | cifar10 / lowres_highchan | 10,949,088 | 120,810 | Bal. acc. 73.88% |
| lowres_highchan_64 | cifar10 / lowres_highchan | 19,317,376 | 178,458 | Bal. acc. 74.15% |
| mlp_128 | cifar10 / mlp | 427,264 | 432,730 | Bal. acc. 50.63% |
| mlp_256 | cifar10 / mlp | 920,064 | 927,834 | Bal. acc. 50.91% |
| mlp_512 | cifar10 / mlp | 2,102,272 | 2,114,650 | Bal. acc. 52.77% |
| mlp_64 | cifar10 / mlp | 205,440 | 209,754 | Bal. acc. 50.22% |
| resnet8 | cifar10 / resnet | 12,501,632 | 311,370 | Bal. acc. 82.60% |
| std_conv_16 | cifar10 / std_conv | 2,212,160 | 84,682 | Bal. acc. 69.47% |
| std_conv_20 | cifar10 / std_conv | 3,318,160 | 109,382 | Bal. acc. 74.02% |
| std_conv_24 | cifar10 / std_conv | 4,645,344 | 135,810 | Bal. acc. 75.38% |
| std_conv_28 | cifar10 / std_conv | 6,193,712 | 163,966 | Bal. acc. 77.10% |
| std_conv_32 | cifar10 / std_conv | 7,963,264 | 193,850 | Bal. acc. 78.36% |
| std_conv_36 | cifar10 / std_conv | 9,954,000 | 225,462 | Bal. acc. 78.33% |
| std_conv_40 | cifar10 / std_conv | 12,165,920 | 258,802 | Bal. acc. 79.78% |
| ds_cnn | kws / kws | 2,656,768 | 169,046 | Bal. acc. 84.53% |
| dense_bottleneck_kws | kws / kws_dense_bottleneck | 115,456 | 119,942 | Bal. acc. 70.77% |
| kws_dw_conv_40 | kws / kws_dw_conv | 1,419,520 | 161,158 | Bal. acc. 82.44% |
| kws_dw_conv_48 | kws / kws_dw_conv | 1,946,880 | 194,422 | Bal. acc. 83.35% |
| kws_dw_conv_56 | kws / kws_dw_conv | 2,555,392 | 228,070 | Bal. acc. 83.47% |
| kws_dw_conv_64 | kws / kws_dw_conv | 3,245,056 | 262,102 | Bal. acc. 83.41% |
| kws_std_conv_20 | kws / kws_std_conv | 1,298,280 | 61,658 | Bal. acc. 84.81% |
| kws_std_conv_24 | kws / kws_std_conv | 1,848,240 | 79,054 | Bal. acc. 84.17% |
| kws_std_conv_28 | kws / kws_std_conv | 2,494,968 | 98,178 | Bal. acc. 84.55% |
| kws_std_conv_32 | kws / kws_std_conv | 3,238,464 | 119,030 | Bal. acc. 84.58% |
| fc_autoencoder_toyadmos | toyadmos / toyadmos_ae | 264,192 | 275,504 | AUC 0.787 |
| mobilenetv2_tiny_vww | vww / mobilenet_vww | 10,656,688 | 1,635,458 | Bal. acc. 79.35% |